\pdfoutput=1
\documentclass[pdflatex,sn-basic,Numbered]{sn-jnl}

\usepackage{graphicx}
\usepackage{subcaption}
\usepackage{amsmath}
\usepackage{amssymb}
\usepackage{csquotes}
\usepackage{booktabs}
\usepackage{setspace}
\usepackage[most]{tcolorbox}
\usepackage{fancyvrb}
\usepackage{fvextra}
\usepackage{tabularx}
\newcolumntype{L}[1]{>{\raggedright\arraybackslash}p{#1}}
\newcolumntype{Y}{>{\raggedright\arraybackslash}X}

\makeatletter
\renewcommand\normalsize{\@setfontsize\normalsize\@xipt{13.6}\abovedisplayskip 12\p@ \@plus2\p@ \@minus1\p@
  \abovedisplayshortskip \z@ \@plus3\p@
  \belowdisplayshortskip 3\p@ \@plus3\p@ \@minus3\p@
  \belowdisplayskip \abovedisplayskip
  \let\@listi\@listI}
\renewcommand\footnotesize{\@setfontsize\footnotesize\@ixpt{11}}
\normalsize
\makeatother

\usepackage{etoolbox}
\makeatletter
\patchcmd{\@maketitle}{\else\vskip21pt\fi}{\else\fi}{}{\errmessage{title patch 1 failed}}
\patchcmd{\@maketitle}{{\hbox to \textwidth{{\Artcatfont\ArtType\hfill}\par}}}{}{}{\errmessage{title patch 2 failed}}
\patchcmd{\@maketitle}{\removelastskip\vskip24pt}{\removelastskip\vskip8pt}{}{\errmessage{title patch 3 failed}}
\patchcmd{\@maketitle}{\removelastskip\vskip24pt}{\removelastskip\vskip8pt}{}{\errmessage{title patch 4 failed}}
\patchcmd{\@maketitle}{\removelastskip\vskip36pt}{\removelastskip\vskip12pt}{}{\errmessage{title patch 5 failed}}
\makeatother

\begin{document}

\title[Language models for life course prediction]{Language models for life course prediction}

\author[1,2]{\fnm{Varun} \sur{Satish}}
\author[3,4]{\fnm{Flavio} \sur{Hafner}}
\author[2,5]{\fnm{Sayash} \sur{Kapoor}}
\author[3,4]{\fnm{Malte} \sur{L\"uken}}
\author[2,5]{\fnm{Lydia T.} \sur{Liu}}
\author[1,6]{\fnm{Tiffany} \sur{Liu}}
\author[7]{\fnm{Juan C.} \sur{Perdomo}}
\author[2,5]{\fnm{Benedikt} \sur{Stroebl}}
\author[8]{\fnm{Keyon} \sur{Vafa}}
\author[2,9]{\fnm{Mark D.} \sur{Verhagen}}
\author*[2,6]{\fnm{Matthew J.} \sur{Salganik}}

\affil[1]{\orgdiv{Office of Population Research}, \orgname{Princeton University}}
\affil[2]{\orgdiv{Center for Information Technology Policy}, \orgname{Princeton University}}
\affil[3]{\orgname{Netherlands eScience Center}}
\affil[4]{\orgdiv{Erasmus School of Social and Behavioural Sciences}, \orgname{Erasmus University Rotterdam}}
\affil[5]{\orgdiv{Department of Computer Science}, \orgname{Princeton University}}
\affil[6]{\orgdiv{Department of Sociology}, \orgname{Princeton University}}
\affil[7]{\orgname{New York University}}
\affil[8]{\orgdiv{Harvard Data Science Initiative}, \orgname{Harvard University}}
\affil[9]{\orgdiv{Leverhulme Centre for Demographic Science}, \orgname{University of Oxford}}

\abstract{Given some information about a person and their environment over time, how well can we predict future outcomes? The conventional approach to predicting life outcomes involves training linear or tree-based models with life course data represented as a rectangle of numbers.
However, this approach often requires simplifying the available data and does not take advantage of recent developments in machine learning.
In this paper, we develop a new approach that uses large language models as foundation models for life outcome prediction. 
We evaluate this approach in the Predicting Fertility Data Challenge (PreFer). PreFer is an attractive setting because it provides a scientifically important, externally defined task; third-party evaluation against strong baselines; and an unusually rich dataset.
During PreFer, we converted multi-domain, longitudinal, and population-scale life trajectory data from the Dutch Population Registry into textual ``books of life'' for millions of people. Then we fine-tuned an open-weight large language model (LLM) on these books in order to predict the PreFer target outcome (whether the person had a child between 2021 and 2023).
We found that our book of life + LLM approach generated predictions more accurate than a simple baseline (boosted decision tree trained on age and sex). Further, a hybrid approach that included traditional supervised learning achieved the second-highest F1 score in PreFer.
Our work during PreFer represents some first steps in developing the book of life + LLM approach, and it creates many open questions.}


\maketitle
{\renewcommand\thefootnote{*}\footnotetext{Corresponding author: Matthew J. Salganik, mjs3@princeton.edu}}

\section{Introduction}\label{sec:intro}

For more than 100 years, life course researchers across the social sciences have worked to understand how individual and contextual factors drive the evolution of life trajectories~\citep{thomas_polish_1918, elder_time_1994, mayer_new_2009}. In this paper and our companion paper~\citep{verhagen_book_2025}, we develop and evaluate a new approach to life trajectory prediction using large language models (LLMs) as foundation models. In order to make the problem concrete, consider the following life trajectory; the person is fictional, but the kinds of data are real.

\begin{quote}
\singlespacing
\setlength{\leftskip}{2em}
\small\sffamily
``Janneke was born female in May 1985 in Amsterdam. From her birth to September 2007, she lived in Amsterdam with her parents and 2 older siblings, one boy and one girl. Janneke graduated from high school in 2003, and she graduated from university in 2007 with a major in mathematics.

In September 2007, she moved to an apartment in Rotterdam and began working full-time. In July 2010, she moved into a new apartment in Rotterdam with a man. At the time she moved in, he had completed university, majoring in chemistry, and worked part-time. In May 2013, Janneke and her partner were married.

In July 2019, Janneke and her husband moved to Groningen, his place of birth, into a neighborhood with a very high proportion of university students. When they arrived in Groningen, Janneke began a new job that paid about 20\% less than her previous job, and her husband began a new job that paid about 30\% more than his previous job.''
\end{quote}

Now imagine information even richer than this, not just about Janneke but about everyone in an entire country. From these millions of interlocking stories, what could we learn about patterns in life trajectories? And, to what extent could we learn patterns that would help us predict future outcomes for people like Janneke? 

The traditional approach to life outcome prediction has two steps: a data step and a learning step. First, in the data step, a researcher converts complex life history data from many people into a single rectangle of numbers, where each row is a person, like Janneke, and each column is a variable about those people, such as their number of siblings or their number of years of education. This data step is often called \emph{feature engineering} by data scientists and \emph{data wrangling} by social scientists~\citep{kindel_improving_2019}. Then, in the learning step, the researcher uses this rectangle of numbers to train a statistical learning model, such as a tree-based model, to predict some outcome, such as a person's income.

This traditional approach, however, has some downsides. For the data step, the process of encoding information about dynamic, networked, and hierarchical life trajectories into a rectangle of numbers requires simplification and information loss~\citep{balan_computerized_1969, karweit_storage_1973, bhrolchain_general_1985, abbott_1988, karweit_data_1998}. For some kinds of descriptive research this information loss is desirable. For predictive research, however, this loss of information can be detrimental~\citep{verhagen_book_2025}. Further, in the learning step, the rectangle of numbers is not the most natural data representation for newer machine learning methods designed for non-tabular data.

Fortunately, developments in machine learning now enable us to change both the data and learning steps simultaneously. Most notably, in the 2010s researchers working on computer vision and natural language processing began to embrace deep learning. For our purposes, this introduced two important shifts. First, deep learning deemphasized manual feature engineering. Second, it facilitated large-scale \textit{transfer learning}~\citep{pan_survey_2010}, where a model trained for one task could effectively be repurposed for a new task. For example, Jean et al.~\citep{jean_combining_2016} wanted to train a model to predict the amount of poverty in a region from a satellite image. Such a model would be useful because satellite images are more readily available than surveys. To accomplish this task, Jean et al.\ started with existing survey-based measures of poverty and then paired these with satellite images. Rather than training a model directly from these pairs, however, they achieved better performance by starting with a pretrained, general-purpose image classifier for basic objects (e.g., cat, car, pizza) and then fine-tuning that classifier to the task of predicting poverty.

The approach of~\citet{jean_combining_2016}, relying on deep learning and transfer learning, is a precursor to an approach that has come to be called \textit{foundation modeling}~\citep{bommasani_2022}. In this approach, a general-purpose model is trained with enormous amounts of data (often internet-scale), and then fine-tuned for many different downstream tasks. For our purposes, the most important aspect of foundation modeling is that the downstream task benefits from the learning that went into the foundation model through a process like transfer learning. Returning to the example of Jean et al., what the model learned in the process of telling the difference between a cat, a car, a pizza, and hundreds of other basic objects turned out to be useful for estimating poverty from satellite images, all without any custom feature engineering.

In some fields of science, researchers have devoted substantial effort to building custom foundation models~\citep{leung_et_al_2023, walsh_et_al_2024, cui_scgpt_2024, waxler_generative_2025, bodnar_foundation_2025}, which can be time-consuming and difficult. Fortunately, for life course research, we believe that pretrained, general-purpose LLMs have the potential to be excellent foundation models because of how they work, what they bring, and what they enable.

First, LLMs work in a way that is aligned with a long tradition in sociology that has argued that life trajectories should be studied as ordered sequences~\citep{abbott_sequence_1995, cornwell_2015, liao_sequence_2022}. LLMs are based on an architecture that handles ordered, variable-length sequences natively and at scale. 

Second, LLMs bring an enormous amount of social context that they acquire during their pre-training process involving virtually all publicly available text~\citep{kozlowski_evans_2025}. Because of this pre-training, they are not starting from scratch when they encounter the concepts and places in Janneke's story (e.g., university degree, Amsterdam). More generally, just as the specific model developed by Jean et al.\ benefited from the upstream work that went into training a general model that learned to distinguish hundreds of basic objects, it is possible that specific models for life outcome prediction could benefit from the upstream work that goes into training an LLM; see~\citet{vafa_2025} for some evidence supporting this idea in the context of predicting a worker's next occupation.

Third, LLMs enable both input and output flexibility. The traditional prediction pipeline is constrained in the kinds of inputs it can use and the outputs it can produce, typically a vector of numbers as input and a scalar output. LLMs, on the other hand, are text-to-text, so any prediction task that can be posed in text and answered with text can, in principle, be done with an LLM~\citep{raffel_exploring_2020}. In this paper, we will take advantage of the input flexibility of LLMs; in the conclusion, we return to the potential for output flexibility to enable new questions about the life course.

These three advantages describe what pretrained, general-purpose LLMs offer today. Looking ahead, the vast effort devoted to improving them---far beyond what could be done by a research group or even an entire academic discipline---may naturally lead to improvements in our approach. However, having an approach that improves with no effort from us is not free. We return to some of the costs of relying on pretrained, general-purpose LLMs in the conclusion.

Our approach to life trajectory prediction, like the traditional approach, has two steps. First, in the data step, we represent each person's life trajectory in a textual ``book of life'', similar in spirit to the story of Janneke's life at the beginning of this paper and described in more detail below. Then, for the learning step, we combine the books and an LLM to produce predictions. Initially, we focused on one of the simplest approaches to the learning step: supervised fine-tuning. Through a process of learning from labeled examples, the LLM was changed from a general-purpose language model into a model specifically trained to predict a target outcome when given a book of life.

We evaluate the predictive performance of this new approach in the Predicting Fertility Data Challenge (PreFer)~\citep{sivak_2024}. PreFer was a prediction challenge in which independent research teams competed to generate the most accurate predictions of which individuals in the Netherlands would have a child between 2021 and 2023 using data up to 2020. The PreFer organizers designed this binary prediction task because of its potential to advance fertility research, long a focus of research in demography for both scientific and policy reasons~\citep{sivak_2024}.

Here, we focus on the phase of PreFer where researchers made these predictions using a rich, population-scale data source: the Dutch Population Registry. The Registry is a collection of administrative records about all individuals and households in the Netherlands, and it is rich enough to write stories like Janneke's about everyone in the country. Under Dutch law, de-identified data files are available to researchers in a secure setting through a carefully governed process~\citep{bakker_2014,sivak_2024}.

PreFer is an attractive setting to develop and evaluate new approaches to life course prediction because it provides a scientifically important, externally defined task, which reduces researcher degrees of freedom~\citep{hofman_prediction_2017}. Working in the context of a prediction challenge also provides third-party evaluation against strong baselines developed by other teams. 

\begin{figure}[t]
    \centering
    \includegraphics[width=0.8\textwidth]{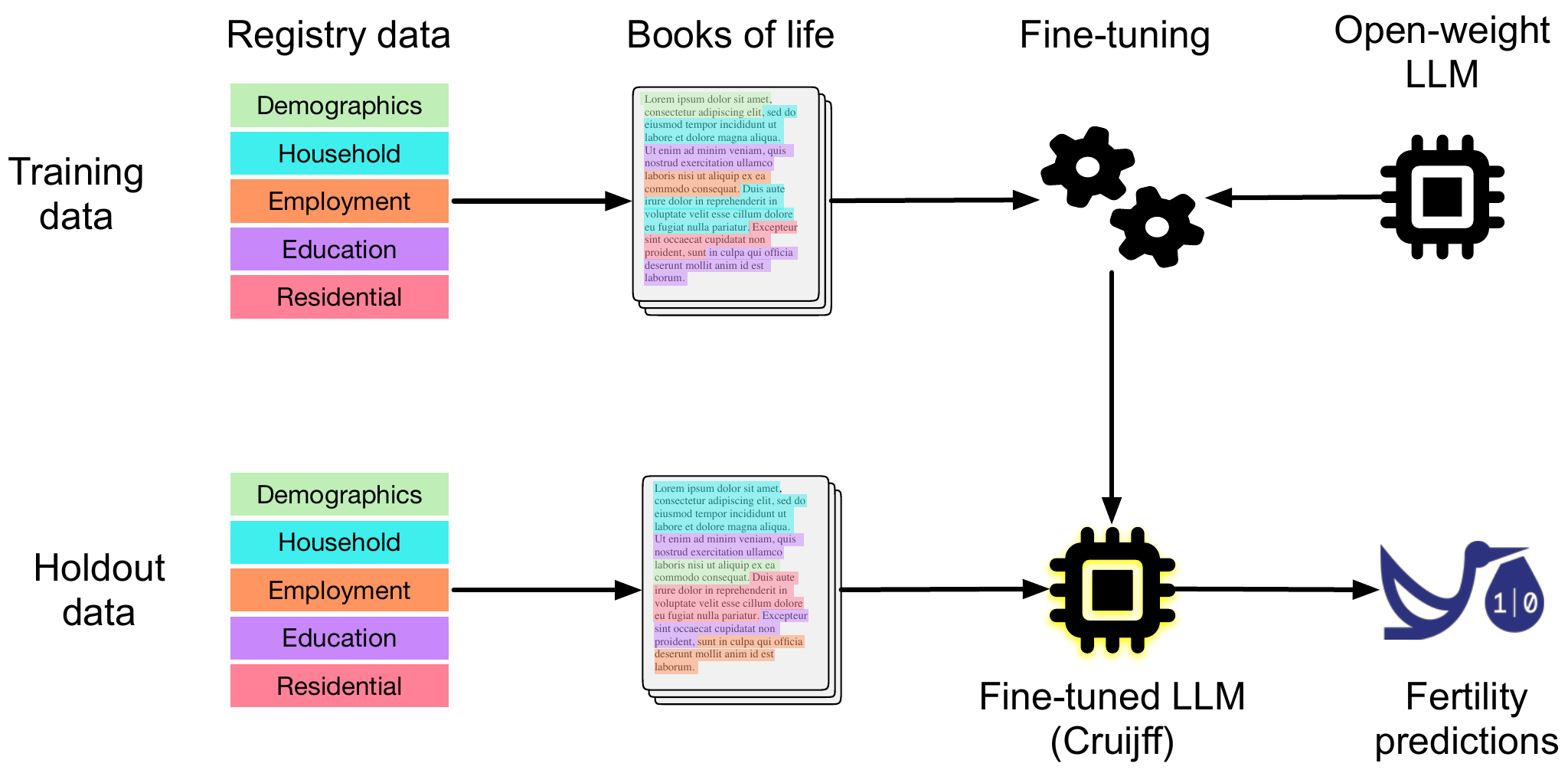}
    \caption{Schematic of our approach to PreFer. Multi-domain life course data from the Dutch Registry were converted into books of life for millions of people~\citep{verhagen_book_2025}. Then the books were used to fine-tune an open-weight LLM. The fine-tuned model, which we named \textit{Cruijff}, was used to make life outcome predictions.}
    \label{fig:schematic}
\end{figure}

Together with our companion paper~\citep{verhagen_book_2025}, we develop the book of life + LLM approach and evaluate it in PreFer. Our companion paper~\citep{verhagen_book_2025} focuses on the data step; it emphasizes the value of text as a data representation for life course data, develops a general theory for constructing books of life from complex log data, such as the Dutch Registry, and releases open-source software (the Book of Life Toolkit; BOLT). In this paper, we focus on the learning step (fine-tuning an LLM with books of life) and describe the complete pipeline as applied to PreFer (Figure~\ref{fig:schematic}). 

Inspired by the Dutch roots of our project, we named our fine-tuned LLMs \textit{Cruijff} after the iconic Dutch footballer Johan Cruijff.\footnote{Johan Cruijff---Cruyff internationally---is associated with a style of play known as \textit{totaalvoetbal} (Total Football). Cruijff's \textit{totaalvoetbal} served as a partial inspiration for our own approach, and much of our work on this project took place in the city of Cruijff's birth, Amsterdam.} During PreFer we created many different versions of \textit{Cruijff} by using different kinds of books of life and different approaches to fine-tuning.

During PreFer we found that the book of life + LLM approach was feasible at a population scale in 2024. Our most important scientific result was that \textit{Cruijff} outperformed a simple age-and-sex baseline, showing that the pipeline was able to learn from the books of life. Our most important result related to the PreFer competition came from a hybrid approach that combined the book of life + LLM pipeline with a traditional pipeline. This hybrid approach produced the second-best F1 score in PreFer, but its performance was attributable to the strength of the traditional pipeline. During PreFer, we faced several computing and access constraints described in Appendix~\ref{app:compute}, so we believe our results should be viewed as a lower bound on what was possible at that time. 

At the end of PreFer, our book of life + LLM approach was awarded a prize for innovation by the PreFer organizers, not because of its predictive performance but because of the kinds of research it might enable. Although the feasibility of the new approach is now clear, its scientific utility outside of the challenge setting remains to be demonstrated, a point we will return to at the end of the paper.

The remainder of the paper is organized as follows. Section~\ref{sec:our_approach} describes our approach to PreFer, Section~\ref{sec:findings} reports our findings, Section~\ref{sec:related_work} connects our approach to other research, published before and after PreFer, and finally Section~\ref{sec:conclusion} concludes with ideas for future research.

\section{Our approach}
\label{sec:our_approach}

Our approach during PreFer involved three main steps. First, we wrote the books of life. Second, we fine-tuned an open-weight LLM (Llama 3.1 8B-Instruct) using the books of life with known outcomes to create a language model specialized as a Dutch fertility predictor. Third, we evaluated the accuracy of the fine-tuned model. Before describing this approach in more detail, we briefly describe PreFer and the context in which we worked; for a more detailed description of the PreFer design, see~\citet{sivak_2024}.

\subsection{PreFer context}
\label{sec:prefer_context}

PreFer had two phases: one using survey data and one using Registry data~\citep{sivak_2024}. In this paper we report results from the phase using Registry data. The target population for this phase was residents of the Netherlands aged 18--45 in 2020---about 6 million people in total. 

The PreFer organizers randomly divided the target population into a PreFer training set of approximately 4.1 million people and a PreFer holdout set of approximately 1.8 million people. We further split the PreFer training set into \textit{Cruijff} training and evaluation sets comprising approximately 3.7 million and 400,000 people, respectively. To avoid leakage between people in the same household, all splits were done at the household level. In order to effectively utilize our limited computing resources, we would sometimes train and evaluate models on samples from the \textit{Cruijff} training and evaluation sets. 

The target outcome in PreFer was having a(nother) child, either biological or adopted, in 2021--2023. The PreFer design called for binary prediction (yes/no) for each individual.  Among the target population, the prevalence of the target outcome was 14.5\%.

There are many ways to score binary predictions of binary outcomes. Often these are derived from counts that categorize cases into four groups: true positives, false positives, true negatives, and false negatives. The PreFer organizers set the target metric for PreFer to be the F1 score (see~\citet{sivak_2024} for motivation):

\begin{equation}
\text{F1 score} = \frac{2 \cdot \text{true positives}}{2 \cdot \text{true positives} + \text{false positives} + \text{false negatives}}.
\label{eq:f1_confusion_matrix}
\end{equation}

In the context of PreFer, the F1 score measures a method's ability to reliably identify people who had a new child while at the same time limiting false-positive predictions~\citep{sivak_2024}. We will describe other interpretations when we present our results. 

All our computation during PreFer took place between July 1 and October 25, 2024, in a secure computing environment that was provided by Statistics Netherlands (CBS), the Open Data Infrastructure for Social Science and Economic Innovations (ODISSEI), and the Dutch National Supercomputing Center (SURF). The combination of the short time window, friction introduced by the secure computing environment, and limited GPU-hours meant that our main goal was exploring the viability of this approach; Appendix~\ref{app:compute} provides more information about these logistical challenges. We view viability as a necessary but not sufficient criterion for scientific and practical utility.

\subsection{Writing the books of life}
\label{section:book_of_life}

The first task facing participants in PreFer was transforming the Registry data into a form that could be used for building a predictive model. We describe the Registry data and our process for writing the books of life briefly below and in detail in our companion paper~\citep{verhagen_book_2025}. 

The Dutch Population Registry is a collection of administrative records about all individuals and households in the Netherlands~\citep{bakker_2014}. Information from the Registry is stored across a wide range of interconnected files that were created by different parts of the government for different purposes. The data files include information from different life domains (e.g., education, employment, assets, marriage), at different temporal resolutions (e.g., daily, monthly, yearly, and time-invariant), and at different units of analysis (e.g., person, person-household, neighborhood). During PreFer, we had access to 22 of these files~\citep{sivak_2024}, and we prioritized working with five files that we thought were both useful for predicting fertility and most likely to benefit from our pipeline (Table~\ref{tab:registry_files}). 

\begin{table}[ht]
\caption{The five Registry files central to our approach during PreFer, with their content, unit of analysis, temporal structure, and the kind of information one record reveals about a person, illustrated using the Janneke example from Section~\ref{sec:intro}. For a complete list of files available in PreFer, see~\citet{sivak_2024}.}\label{tab:registry_files}
\small
\begin{tabularx}{\textwidth}{@{}L{2.3cm}L{2.3cm}L{2.4cm}L{1.6cm}Y@{}}
\toprule
File & Content & Unit of analysis & Temporal structure & Example \\
\midrule
\textit{Spolisbus} & Employment records & Person--Employer--Month & Monthly & March 2010: monthly record of Janneke's full-time employment at employer X (wage, hours, contract type) \\
\textit{Huishoudensbus} & Household spells & Person--Household & Daily & 2010 to 2013: Janneke as a partner in an unmarried-couple household \\
\textit{Persoontab} & Demographic information at birth & Person & Fixed at birth & Janneke: female, born May 1985 in Amsterdam, with parental information \\
\textit{Hoogsteopltab} & Educational records & Person--Year & Yearly & 2007: Janneke's highest attainment becomes university degree (mathematics) \\
\textit{Objectbus} & Residential records & Person--Object & Daily & From July 2019: Janneke in housing unit X located in neighborhood Y in Groningen \\
\bottomrule
\end{tabularx}
\end{table}

Each of the Registry files was individually well-structured, but collectively they could not immediately be used for the goal of PreFer because they were organized around domains---education, employment, housing---not people. The information in the files needed to be integrated and reorganized before it could be used.

As far as we know, the approach used by all other teams during PreFer was to represent the data as a rectangle of numbers. Somewhat more poetically, one of our social science colleagues described the process as \textit{asking survey questions to registry data}. In other words, a researcher would create a survey question that could have been asked to a person and then ``ask'' that question to the Registry data, writing code to extract the answer. The full set of answers to these survey questions yields a vector of numbers that the researcher thinks captures important information about each person. This process could be called a variable-based approach to representing life course data.

As we describe in more detail in our companion paper, we chose to represent information about a life trajectory in a \textit{book of life}~\citep{verhagen_book_2025}. A book of life is a text-based description of a person's life trajectory in context and over time.\footnote{The name ``book of life'' was inspired by~\citet{dunn_record_1946}.} A book of life can include information about a person's demographics, education, employment history, and household composition. It can also include similar information about people socially connected to the focal person. Finally, it can include contextual information about a person's household, neighborhood, workplace, school, and family. 

In other words, we think of the book of life as a flexible container for different kinds of information about a person and their environment over time. The example book of life for Janneke at the start of the paper includes three main types of complexity that we wanted to be able to capture in the books: temporal complexity (variable-length sequences of events with meaningful ordering, gaps, and durations), network complexity (attributes and trajectories of connected people), and multi-level complexity (contextual information at different units of analysis, such as household or neighborhood). Additional information about how we constructed the books and how this approach could be used outside of PreFer is described in Verhagen et al.~\citep{verhagen_book_2025}. Some examples of the kinds of books we used during PreFer are in Appendix~\ref{app:example_books}.

We started PreFer imagining writing stories like Janneke's but hundreds of pages long. However, we quickly realized that this would not be possible given the constraints of PreFer. Unexpectedly to us, the main barrier was not data but compute, specifically the specialized hardware (GPUs) needed to fine-tune LLMs with millions of books. Therefore, during PreFer we ended up with books that were about 1,000 tokens long, approximately 3 pages~\citep{verhagen_book_2025}. Many of these compute constraints were specific to working with secure data in 2024 and will probably not arise in other settings (Appendix~\ref{app:compute}). 

One unexpected benefit of this computing constraint is that it led us to develop a new way to create the books of life that consistently improved predictive performance. When we started PreFer, we were focused on including as much potentially relevant information as possible. However, after running into the compute constraint, we switched from focusing on signal volume to signal density. In other words, we tried to put as much useful information as possible in as few tokens as possible (tokens are the unit of information processing in LLMs; see~\citet{ji_overvew_2026} for more background).

Our first---and because of time constraints, only---attempt to increase the density of information was to integrate a traditional prediction pipeline inside our book of life + LLM pipeline. More specifically, we trained a boosted decision tree to predict the PreFer outcome using a high-quality tabular representation of the Registry data created by the PreFer organizers. This tabular dataset, called the ``starter package'', included variables taken directly from the Registry (such as level of education, partnership status, and personal income), as well as features engineered by the PreFer organizers because of their potential relevance to PreFer (e.g., age of the youngest child in 2020, total number of marriages and partnerships by the end of 2020, household income and composition, neighborhood characteristics); for more details on the starter package, see~\citet{sivak_2024}. 

Next we included these predictions in the books of life by simply adding: ``prediction from another model: \{\{number\}\}'', where number is replaced by the prediction from the traditional prediction pipeline. This phrase---just a few tokens in length---implicitly includes a dense summary of the entire PreFer starter package. In addition to changing the density of the books, we imagined it might be easier for the LLM to improve on a strong baseline---in effect, to learn some of the residual that the traditional pipeline leaves behind---than to learn the whole prediction from scratch.

We call books that contain only Registry data ``standard books'' and books that contain Registry data and results from a traditional pipeline ``enriched books''. As we will show in Section~\ref{sec:findings}, \textit{Cruijff} with enriched books performed better than \textit{Cruijff} with standard books. Our ability to quickly change our pipeline at the end of PreFer illustrates the value of input flexibility.

\subsection{Fine-tuning an open-weight LLM}
\label{sec:fine-tuning}

For the purposes of this paper, the best way to think about language models is as functions that take text as input and return text as output. In our case, the input could be a book of life and the output could be a fertility prediction.  In a language model, the mapping between the inputs and outputs is determined by a set of numeric weights. The relationship between a language model and its weights is similar to the relationship between a linear regression model and its weights; in both cases, the weights control the outputs that the model generates from a given input. Creating a quality language model is a huge area of research, but in our work, we treat these language models as given.

At the beginning of PreFer, we had to pick a language model to use as our foundation model, and this choice was shaped by the secure computing environment. We could not bring the data to the model, as is required with commercial closed-weight models (e.g., Claude, Gemini, GPT); no data were allowed to leave the secure computing environment. Instead, we had to bring the model to the data. That meant we had to use an open-weight model that we could host ourselves inside the environment (for more on the distinctions between closed-weight and open-weight models, see~\citet{solaiman_gradient_2023}). Among the available open-weight models at the time, we thought Llama 3.1 8B-Instruct~\citep{llama3_2024}---hereafter Llama---would give us the best performance given the hardware available (Appendix~\ref{app:compute}).

The easiest way to make fertility predictions with Llama is just to ask it. In other words, we could input a book of life into the model and ask if the person will have a child. We did not expect this approach---sometimes called ``zero-shot''~\citep{chae_large_2026}---to yield the best possible performance, because it does not take advantage of the massive amount of information in the training set. Instead, we sought to use these millions of labeled examples---books with outcomes---to turn Llama from a general-purpose language model into a Dutch fertility predictor.

There are many ways of adapting a general model to a more specialized task, and we intentionally chose to use one of the most common: supervised fine-tuning~\citep{zhang_instruction_2026}. Supervised fine-tuning of a language model is conceptually similar to supervised learning with models such as boosted decision trees. In both cases, weights are learned iteratively in order to maximize predictive accuracy for a task. The key difference is the initial condition. In supervised learning, the weights generally begin at zero or some randomly chosen value and are then updated based on example input-output pairs. However, in our supervised fine-tuning, we began with the Llama weights, $W_{\text{Llama}}$, which were already learned for general-purpose language modeling. These weights bring with them a tremendous amount of information acquired during pre-training. Then we iteratively updated these weights based on the examples in the training data to obtain a new set of weights. The examples had the following form: input: book of life, output: ``0'' or ``1''.\footnote{During both fine-tuning and evaluation, the examples were wrapped in a very simple template: \texttt{"Predict 1 or 0:\textbackslash{}n\{\{book\_of\_life\}\}\textbackslash{}n---\textbackslash{}nPrediction:\textbackslash{}n"}. We did not explore prompt engineering because we were doing extensive fine-tuning.} We note that this is the simplest possible use of output flexibility, a point we return to in the conclusion.

We tried the two most common supervised fine-tuning techniques at the time of PreFer: full fine-tuning and LoRA~\citep{hu_lora_2022}. At the end of the supervised fine-tuning process, we had a new set of weights, $W_{\text{Cruijff}}$, that were designed for using books of life to generate ``0'' or ``1'', the predictions of the PreFer outcome.\footnote{The hyperparameters we used for fine-tuning changed across runs, but typical values were a context length of 1024, batch size of 4, and learning rate of 0.0001. In order to conserve memory on the GPU we used Llama with 4-bit quantization~\citep{dettmers_qlora_2023}.} 

One important thing to note about supervised fine-tuning is that it requires orders of magnitude fewer computing resources than creating a language model from scratch. For example, Llama 3.1 8B-Instruct, the open-weight LLM we fine-tuned for \textit{Cruijff}, utilized 1.46 million GPU-hours for training (1 GPU-hour is a unit of measurement representing one hour of effort from a standardized GPU)~\citep{llama3_2024}. However, our longest fine-tuning run required 10,000 times less compute for training (only 120 GPU-hours). The difference in computing time comes in part from the fact that our pipeline does not start from scratch but instead builds on an already powerful model.

\subsection{Evaluating the new model}
\label{sec:evaluation}

As is standard in machine learning, we evaluated the model by making predictions in held-out data. To generate predictions using a book of life, we input a book of life into \textit{Cruijff} and extracted the next-token probabilities. After fine-tuning, we did not constrain the generation process in any way because after many examples with binary outcomes, \textit{Cruijff} would spread its next-token probability onto either ``0'' or ``1'', which we denote $\hat{p}_{0, i}$ and $\hat{p}_{1, i}$, respectively.\footnote{Across runs, $\hat{p}_{0, i} + \hat{p}_{1, i} \approx 1$, so in our analysis we used $\hat{p}_{1, i}$ without any kind of normalization.}

For PreFer, we were required to submit binary labels ``0'' or ``1'', not probabilities. Therefore, we converted probabilities to binary labels using a classification threshold:

\begin{equation}
    \hat{y}_i = \mathrm{1} \big[ \hat{p}_{1, i} \geq \tau \big],
\label{eq:tau}
\end{equation}

where $\tau$ was learned on the sample of the \textit{Cruijff} evaluation set used in each run in order to maximize the F1 score.\footnote{For example, the $\tau$ from the best \textit{Cruijff} with standard books was 0.182.}

During PreFer, we calculated the F1 score on data from the \textit{Cruijff} evaluation set for many different versions of \textit{Cruijff}, where a version of \textit{Cruijff} is defined by a set of books of life and a supervised fine-tuning procedure. And, as is common, we evaluated different versions of \textit{Cruijff} at different stages of the training process. For example, in some runs we would train \textit{Cruijff} with the first 10\% of the data used for training, evaluate its performance, then continue training on the next 10\% of the data used for training, and evaluate again, and so on, enabling us to produce learning curves~\citep{viering_shape_2023}. 

At the end of PreFer, we picked one version of \textit{Cruijff}, a version with enriched books, and submitted our predictions for the PreFer holdout set. Therefore, we have performance estimates for \textit{Cruijff} with standard books only on data from the \textit{Cruijff} evaluation set.

\section{Results}
\label{sec:findings}

We completed 69 runs of \textit{Cruijff}---46 using standard books and 23 using enriched books---between July 1 and October 25, 2024. These runs were focused on the scientific goal of PreFer: maximizing the F1 score on the holdout set. We were not able to do any additional \textit{Cruijff} runs after PreFer because of logistical constraints (Appendix~\ref{app:compute}). All performance estimates of \textit{Cruijff} with standard books come from the \textit{Cruijff} evaluation set, and all other overall performance estimates come from the PreFer holdout set (see Section~\ref{sec:evaluation}). Estimated 95\% confidence intervals reflect uncertainty due to the finite size of the set used to evaluate the model. We organize our findings around three results and then share four impressions.

\begin{figure}[t]
    \centering
    \includegraphics[width=0.8\textwidth]{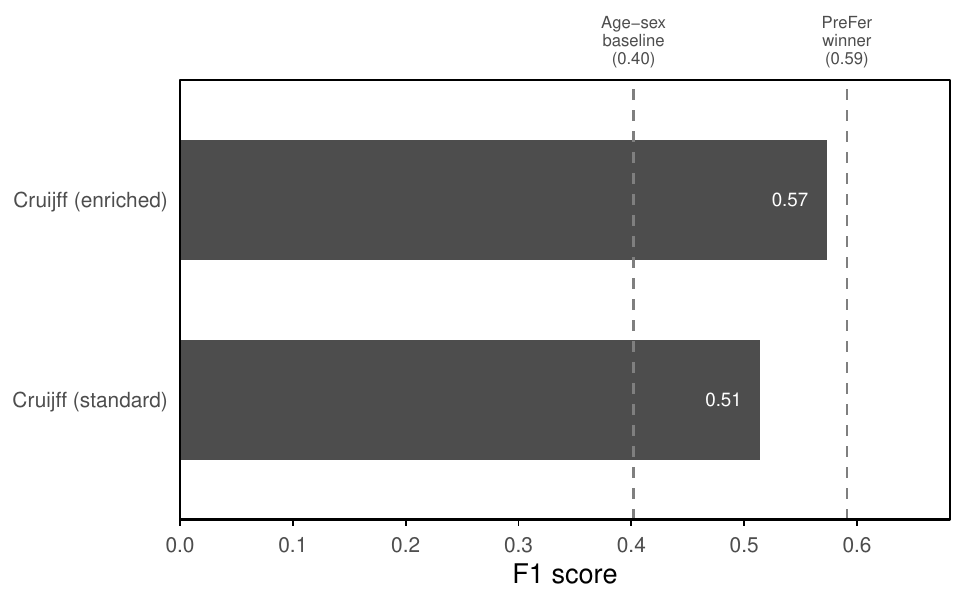}
    \caption{F1 scores from the best-performing \textit{Cruijff} with standard books and our PreFer submission with enriched books. Results are compared to the PreFer winning model and a baseline model (boosted decision tree trained on age and sex). Results from \textit{Cruijff} with standard books come from a sample of the \textit{Cruijff} evaluation set; all other estimates come from the PreFer holdout set.}
    \label{fig:f1}
\end{figure}

First, \textit{Cruijff} was able to learn from the book of life. Our best run with a standard book had an F1 score of 0.51 [0.49, 0.53]. This score was substantially better than a simple benchmark model: a boosted decision tree trained on age and sex (F1 = 0.40; Figure~\ref{fig:f1}).\footnote{The estimated magnitude of this gap should be interpreted with some caution. We used data from the \textit{Cruijff} evaluation set to evaluate the \textit{Cruijff} models trained with standard books and then we selected the best. Using the same data to evaluate and select can, in some situations, lead to selection-induced optimism~\citep{cawley_over_2010,mania_model_2019,andrews_inference_2024}. We no longer have access to the data we would need to estimate this potential optimism. We note, however, that the F1 score of the best-performing run of \textit{Cruijff} with standard books has an estimated standard error of 0.01 (it was evaluated on a sample of 10,000 people). Because the gap is about 10 times larger than the estimated standard error of this run, we believe that selection-induced optimism is very unlikely to change our substantive finding.} Our best-performing standard book contained time-invariant demographic variables (from \textit{Persoontab}) and the last five household spells (from \textit{Huishoudensbus}), where a household spell is a period of time during which a person's household composition is fixed. The fact that \textit{Cruijff} with standard books outperformed the age-and-sex baseline---which we consider to be our most important scientific result---demonstrates that the book of life + LLM approach was viable in 2024. 

Second, \textit{Cruijff} with enriched books was competitive with the best traditional approaches. The model we submitted to PreFer came in second overall with an F1 score of 0.57 [0.571, 0.575] (Figure~\ref{fig:f1}). This score was achieved using books containing age, sex, some basic demographic information (from \textit{Persoontab}), the last 10 geographic location spells (from \textit{Objectbus}), the last household spell (from \textit{Huishoudensbus}), and the predicted probability from the boosted decision tree trained on the PreFer starter package.\footnote{This boosted decision tree was trained on the 3.7 million people in the \textit{Cruijff} training set.} This performance was substantially higher than the age-and-sex model (F1 = 0.40), but it was still lower than the PreFer winner (F1 = 0.59).

This second-place result, however, needs an important qualification, which is our third finding. Among the books we tried, \textit{Cruijff} with enriched books had about the same F1 score as the traditional supervised learning pipeline that went into them. In other words, \textit{Cruijff}'s strongest performance came from the embedded tabular pipeline, not from anything the LLM added on top of it. This finding, however, requires some qualification as well. We only began exploring enriched books at the very end of PreFer, and we only had time to try the simplest possible approach. Given that, we think it would be premature to conclude that the enriched books will never outperform the tabular model included in them. We consider this an open empirical question, and we expect that approaches that combine a traditional prediction pipeline and the book of life + LLM pipeline will be an exciting future direction for research, a point we return to in the conclusion.

It can be difficult to interpret differences in F1 scores substantively because the F1 score lacks a simple interpretation in terms of the predictions and outcomes~\citep{christen_review_2023}. For the purposes of this paper, we interpret it as a reasonable single-number summary of two more interpretable measures---precision and recall---that are defined as: 

\begin{equation}
\text{precision} = \frac{\text{true positives}}{\text{true positives} + \text{false positives}},
\label{eq:precision}
\end{equation}

\begin{equation}
\text{recall} = \frac{\text{true positives}}{\text{true positives} + \text{false negatives}}.
\label{eq:recall} 
\end{equation}

It turns out that the F1 score is the harmonic mean of precision and recall~\citep{christen_review_2023}:

\begin{equation}
\text{F1 score} = 2 \cdot \frac{\text{precision} \cdot \text{recall}}{\text{precision} + \text{recall}}.
\label{eq:f1}
\end{equation}

To develop more insight about precision and recall in the context of PreFer, precision (Eq.~\ref{eq:precision}) can be thought of as an answer to the question: Of the people predicted to have a child, what fraction actually had a child ($\mathrm{Prob}[y = 1 \mid \hat{y} = 1]$)? Precision reflects a lack of false alarms: the higher the precision, the fewer the false alarms (where a false alarm is predicting a child that does not arrive). On the other hand, recall (Eq.~\ref{eq:recall}) can be thought of as an answer to the question: Of the people who had a child, what fraction were predicted to have a child ($\mathrm{Prob}[\hat{y} = 1 \mid y = 1]$)? Recall reflects a lack of misses: the higher the recall, the fewer the misses (where a miss is failing to predict a child when there is one).

\begin{figure}[t]
    \centering
    \includegraphics[width=0.8\textwidth]{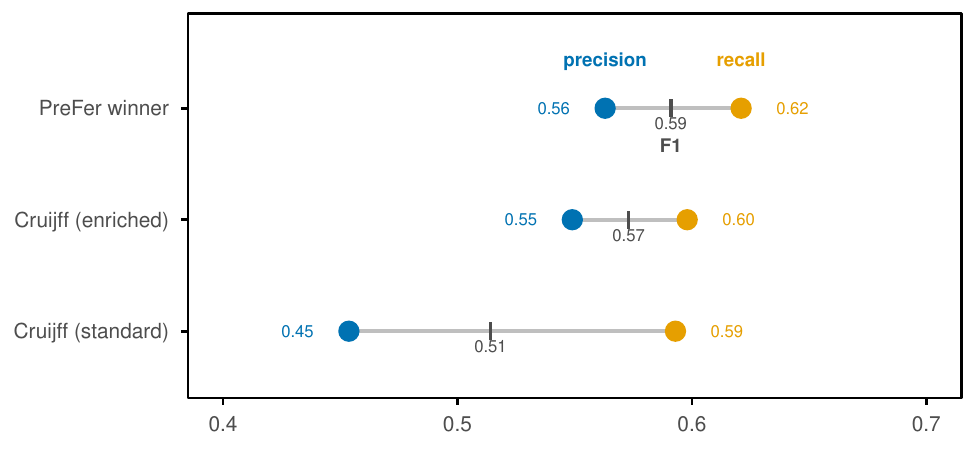}
    \caption{Precision and recall from the best-performing \textit{Cruijff} with standard books, our PreFer submission with enriched books, and the PreFer winning model. Results from \textit{Cruijff} with standard books come from a sample of the \textit{Cruijff} evaluation set; all other estimates come from the PreFer holdout set.}
    \label{fig:precision_recall}
\end{figure}

Figure~\ref{fig:precision_recall} plots the precision and recall for three models: the best \textit{Cruijff} (standard), our PreFer submission with enriched books, and the winner of PreFer; it illustrates two important patterns. First, all three models had higher recall than precision. In other words, errors for these models were more likely to be false alarms than misses. Second, the main improvement for \textit{Cruijff} (enriched) relative to \textit{Cruijff} (standard) was an increase in precision (0.45 [0.43, 0.48] to 0.55 [0.547, 0.551]); there was almost no change in recall. In other words, including the prediction from a strong traditional pipeline helped reduce false alarms but did not help reduce the rate of misses. 

We can also use the precision and recall numbers to illustrate the kinds of improvements that would be needed for a new version of \textit{Cruijff} (enriched) to match the F1 score of the PreFer winner. The improved model would need to increase precision from 0.55 to 0.58 with no decrease in recall, increase recall from 0.60 to 0.64 with no decrease in precision, or some combination of these improvements.

Whereas the findings above rest on systematic evaluation, we now share four impressions from our experimentation. We report these because they may be useful to others, but we emphasize that they are suggestive rather than conclusive, since we did not vary these factors systematically. First, among the books we used, the information that was included seemed to be much more important than how it was included (e.g., English vs.\ Dutch, order). Second, among the runs we did, we did not see much effect of changing the hyperparameters that governed the fine-tuning. Third, we consistently found better results from LoRA than full fine-tuning, which we found surprising and did not have enough time to explore. Fourth, contrary to our expectations, with the enriched books all the learning happened before the first checkpoint, even as we increased the sample size by a factor of 10. This plateau could be because our learning approach was not able to fully take advantage of the available data. Naturally, we think future research should explore this observation further.

Overall, we believe that our most important result from PreFer is that our book of life + LLM approach was viable, even given the state of open-weight language models in 2024 and the challenges introduced by the secure computing environment (Appendix~\ref{app:compute}). Next, we situate our approach in the context of related work.

\section{Related work}
\label{sec:related_work}

Our approach sits at the intersection of two areas: language models for social research and new approaches to life outcome prediction. Next we will situate our work in each area, including research that has appeared after PreFer.

\subsection{Language models for social research}

Many social researchers are trying to figure out how LLMs should---and should not---be used in social research. One popular strand of this work focuses on using LLMs as stand-ins for people: either as research assistants for labor-intensive tasks such as qualitative coding and classification~\citep{egami_using_2024, bail_2024, chae_large_2026, than_2025} or as participants in surveys and experiments~\citep{argyle_out_2023, bisbee_synthetic_2024, kim_ai-augmented_2026, kozlowski_evans_2025, broska_2025, anthis_at_al_2025, suh_language_2025, wang_large_2025, hullman_this_2026, peng_digital_2026, park_llm_2026, rothschild_responsible_2026}. Our work instead focused on enabling a new workflow to learn from existing data. While our approach is relatively new to life course research, each of our two main steps builds on prior work.

Our data step of representing life course data as books of life is related to other work that could be called \textit{data-as-text}, which converts non-text data into textual form. For example, other scholars have converted tabular data~\citep{hegselmann_tabllm_2023, gardner_2024, cruz_evaluating_2024, dinh_lift_2022} and time series data~\citep{arai_evaluating_2025} into text for analysis with an LLM.\footnote{This data-as-text work complements existing social science research in the text-as-data tradition, which seeks to use quantitative methods to study data that begin as text, such as political speeches~\citep{gentzkow_text_2019, grimmer_text_2022}.} Our work extends this prior work because of the complexities in the Registry data, such as temporal complexity, network complexity, and multi-level complexity~\citep{verhagen_book_2025}.

The learning step of our approach---using the books of life to fine-tune an open-weight LLM---is deeply related to the foundation model paradigm that starts with general-purpose models and then customizes them for specific tasks~\citep{bommasani_2022}. Prior work on fine-tuning has found that performance of fine-tuned LLMs is highly related to the task and nature of the data used for fine-tuning~\citep{zhang_when_2024}, and our work extends this prior work by working with a new task and type of data.

\subsection{New approaches to predicting life outcomes}

Conventional approaches to predicting life outcomes use data represented as a rectangle of numbers and models that are linear or tree-based. Responding to evidence that these conventional approaches have not generated highly accurate predictions (e.g.,~\citet{salganik_et_al_2020}), an emerging literature has sought to develop new approaches. These new approaches often represent life course data as sequences (rather than rectangles of numbers), use transformer models trained on the sequences, and sometimes use a foundation model (either trained from scratch or a general-purpose LLM). 

For example, working in the context of the labor market,~\citet{vafa_2024_career} trained a foundation model on a non-random sample of 24 million resumes and then fine-tuned the model using longitudinal data from the National Longitudinal Survey of Youth and the Panel Study of Income Dynamics. They found that the fine-tuned model outperformed econometric baselines for forecasting career outcomes and could be usefully incorporated into wage prediction models. Similarly, working in the domain of health,~\citet{shmatko_2025} trained a transformer model on sequences of ICD-10 diagnosis codes, and then used the trained model to generate predicted sequences of future medical events from a starting sequence. They found that these synthetic health trajectories provide meaningful estimates of potential disease burden up to 20 years in the future. Other notable examples in this broad area of work include using transformer models to predict labor market sequences near retirement~\citep{vecgaile_et_al_2025} and using graph neural networks to predict schooling behavior~\citep{garcia-bernardo_prediction_2025}.

Two papers most directly influenced our work during PreFer. First,~\citet{savcisens_2023} used data from the Danish Registry, which is similar to the Dutch Registry, to create sequence-level representations of individual human life trajectories. They then trained a BERT-like foundation model on these sequences. Finally, they fine-tuned their model for different prediction tasks such as personality and early mortality. Second,~\citet{vafa_2025} converted into text single-domain career information from longitudinal survey data (the National Longitudinal Survey of Youth and the Panel Study of Income Dynamics) and then used the text to fine-tune a pretrained, general-purpose open-weight LLM. They then used the fine-tuned model to predict future occupational trajectories. They found that fine-tuning an open-weight LLM led to better performance than fine-tuning a foundation model trained from scratch on a corpus of resumes, as was done in~\citet{vafa_2024_career}. This finding from~\citet{vafa_2025} is emerging evidence for the claim we made earlier that pretrained, general-purpose LLMs have advantages over custom foundation models for some life outcome predictions. Our work during PreFer could be thought of as bringing together ideas from~\citet{savcisens_2023} and~\citet{vafa_2025}, specifically the combination of complex registry data and open-weight LLMs, a combination that we think is exciting for the reasons described in this paper.

Subsequent to our work during PreFer, we learned about two papers that are directly relevant. First,~\citet{stark_using_2026} converted multi-domain Swedish registry data into text and used various natural language processing techniques to predict residential mobility. Second,~\citet{liu_lifesentence_2026} converted multi-domain longitudinal survey data from the German Socio-Economic Panel into text and then used it to fine-tune an open-weight LLM for 18 different tasks.

Although our work and these related papers share some characteristics, they also differ in other ways, such as how they combine data and language models, the prediction tasks they attempt, and the metrics they use to evaluate performance. This quickly growing body of work suggests a promising research direction and highlights the need for future research to understand the trade-offs between these approaches. Data challenges like PreFer may be a particularly fruitful setting for this comparative work, because they provide an externally defined task, third-party evaluation, and strong baselines built by other teams.

\section{Conclusion}
\label{sec:conclusion}

This paper develops a new approach to life outcome prediction using language models. In PreFer, we found that an approach that combined our new pipeline with a traditional pipeline had the second-highest F1 score. However, more important for settings beyond PreFer, we found (1) the book of life + LLM approach---with no involvement from a traditional pipeline---produced more accurate predictions than a baseline model (boosted decision tree trained on age and sex) and (2) our new approach and the traditional approach can be integrated in ways that, we hope, will lead them to be seen as complements. Now that we have demonstrated viability, we believe the next step is to try to understand scientific utility outside of a challenge setting. We see three paths forward focused on: improving predictive accuracy for single outcomes, creating predictions of trajectories, and moving from prediction to understanding. 

One way to demonstrate the utility of the book of life + LLM approach is to produce more accurate life outcome predictions than are possible with other methods. These improved predictions would be incredibly useful in some settings, such as disease screening programs where researchers only want to screen those at highest risk for developing a disease in order to avoid false positives. Based on our experience during PreFer, we see several possible approaches to improved predictive accuracy. First, we wrote the books of life in a format that seemed reasonable, but it is possible other ways of writing the same information would lead to different results; for more on the rich---and mostly unexplored---design space for the books of life, see~\citet{verhagen_book_2025}. Based on our empirical results, we think the enriched books, which combine a dense summary of tabular data with data that are harder to tabularize, are an exciting hybrid to explore further. Our approach to fine-tuning also remains to be understood and improved, especially given the finding that we were not able to effectively make use of all of the books we had during training. Given new approaches to writing books and fine-tuning, it is important to test for scaling laws, whereby we can measure how model performance varies as the amount of training data, compute, and LLM size increase. Prior work by~\citet{zhang_when_2024} suggests that these scaling laws can vary by domain, and we do not yet have any evidence in the context of life outcome prediction.

Beyond improved accuracy, a second way to demonstrate utility is to generalize the kinds of predictions we make. In some ways PreFer was a wonderful testbed, but PreFer also constrained us to work on a problem that can be addressed with a traditional approach. In particular, given the design of PreFer, we focused on input flexibility (generating the books of life), but we have yet to explore output flexibility. A future direction will be to take advantage of output flexibility to move from predicting a single outcome at a fixed point in time to predicting full sequences. For example, as described above,~\citet{shmatko_2025} developed a generative model that takes in a sequence of ICD-10 diagnosis codes and then outputs a predicted future sequence of ICD-10 codes up to 20 years into the future. In our setting this is akin to the ability to take in a book of life and then output a realistic continuation of the story. The ability to generate trajectories would enable new questions about the sequence, timing, and ordering of events, all core topics of life course research. Further, the ability to generate hundreds of possible future lives provides a natural framework for uncertainty quantification, something that is missing from our current approach, but which is common in meteorology~\citep{bauer_quiet_2015}.

Beyond prediction altogether, we hope the book of life + LLM approach enables new research focused on understanding the life course, research for which predictive accuracy on held-out data is not the ultimate metric. For example,~\citet{beck_more_2026} were focused on understanding the relationship between declining childbearing and increasing education in Norway. There is ample evidence that education and childbearing are related to each other, but the relationships are complex, unfold over time, and are shaped by larger societal changes. Therefore, they created an individual-level, multistate Markov model of educational enrollment, attainment, and childbearing. From this model they concluded that increased education is not the main fertility barrier in contemporary Norway, which is a substantive claim about a social process, not a measure of predictive accuracy. Their intentionally simplified multistate model enables them to make this substantive claim, and the book of life + LLM approach offers the potential for much richer generative models of life trajectories that could be directed at many such questions. How one would develop---and evaluate---interpretable, trustworthy, substantive claims from these kinds of generative models is itself an open question.

In addition to work focused on improvement, generalization, and understanding, future work should also focus on identifying limitations. In the introduction we described the advantages of pretrained, general-purpose LLMs because of how they work, what they bring, and what they enable. These LLMs also introduce problems, in part because they are being developed for very different purposes. The act of repurposing LLMs for life course research will require creativity and care~\citep{salganik_bit_2018}, and this responsible repurposing will be made more difficult because commercial incentives around the models often work against transparency. An area of particular concern in life course research is bias that can be introduced from certain kinds of training data~\citep{gallegos_bias_2024, bai_explicitly_2025}. Some problems with LLMs will fade as models improve, but we think that concerns about transparency and bias will persist and may intensify.

Research that combines rich social data with potentially powerful predictive models---either improving on existing questions or opening up new questions---naturally raises important questions about ethics and governance. Given current levels of performance and understanding, we strongly advise against using the book of life + LLM pipeline for high-stakes decisions about people. Further, we believe that anyone seeking to do so should be expected to document the benefits of this procedure over a simpler method. While we do not think these methods should be used in high-stakes settings at this time, we do think that research about them is appropriate in well-governed settings, such as PreFer~\citep{sivak_2024}.

We began PreFer hoping to develop a new approach to studying the life course. Our results in PreFer show that this approach is feasible and also creates many open questions. While some of these questions may seem new, we see them as part of the more than 100-year tradition of social researchers seeking to collect, organize, and analyze information to help us understand how lives evolve over time, across domains, and in context.

\backmatter

\appendix

\section{Computing environment}
\label{app:compute}

In this appendix we describe an important contextual factor that shaped our design, implementation, and testing of \textit{Cruijff}: the secure computing environment housing Dutch Registry data. 

Data from the Registry are held in a secure multi-tiered computing environment consisting of a basic computing system (similar to a desktop server) and a high-performance computing system.\footnote{The high-performance computing system is named the ODISSEI Secure Supercomputer (OSSC). For more about its design see~\citet{scheerman_secure_2021}.} Access to the environment was restricted to individuals who received permission from Statistics Netherlands, were physically located within the European Economic Area (or a small number of other countries), and were using approved software to connect to the secure environment. 

The high-performance computing system had NVIDIA A100 GPUs with 40~GB of VRAM. The GPU nodes we used needed to be reserved at least 5 days in advance for a fixed block of time, not to exceed 120 hours. Given the computing credits we had available, we had roughly 7,000 GPU-hours available in total during PreFer. To put these GPU-hours in context, the longest training runs we did took approximately 120 hours to complete. All training we conducted during PreFer took place on a single GPU; when we had multiple GPUs available, we did runs in parallel.

While we expect the computing hardware around secure data to improve, we expect the three main sources of friction we encountered---isolation, inspection, and gradation of access---to persist.

First, the entire secure computing environment was isolated from the internet. This prevented us from using third-party services to monitor our fine-tuning. Further, it added friction because we could not install software ourselves.

Second, everything imported into or exported out of the environment required rigorous human inspection by Statistics Netherlands, typically lasting between one day and one week (where the actual time was somewhat unpredictable). In terms of imports, this review included things like code we wrote, but also LLMs and Python packages, which are substantially more time-consuming to review. In terms of exports, because of Statistics Netherlands's disclosure avoidance policies, we were not able to export individual-level information (e.g., individual-level predictions). This meant that model evaluation metrics for review by the entire team had to be aggregated.

Third, our 11-member team operated with a gradation of access (in our case, three levels). Six members had no access; they could only view results that had been exported and write code that had to be imported. Three had access to the basic computing system, which could be used to analyze results, but two of the three could only access the system after traveling to Europe. Finally, only two members of our team had access to the high-performance computing system that was needed to fine-tune the LLMs and generate new results. These two researchers also supported all other teams participating in PreFer.

These three main sources of friction were put in place to increase the security of the data. However, they had the unintended effect of making this kind of research more difficult. Since we expect these sources of friction to persist, coming up with workflows that address them can be an area for future research.

\section{Example books of life}
\label{app:example_books}

In this appendix, we include two stylized examples of the books of life we used during PreFer. See our companion paper for more about the books of life~\citep{verhagen_book_2025}. All of the data in these books are fake.

\subsection{Book of life with information only about the target person}

Here is a very simple book of life that includes some information about birth (from \textit{Persoontab}) and residential location (from \textit{Objectbus}).

\begin{small}
\begin{Verbatim}[breaklines=true]
This is the book of life of {{idnum-1}}.

Sex at birth: Male. Date of birth: Jul 1993.

From Jul 31 1993 until Sep 12 2012 {{idnum-1}} lived in a residential house in neighborhood Plantagebuurt in municipality Amsterdam.

From Sep 12 2012 until ongoing {{idnum-1}} lived in an apartment in neighborhood Grachtengordel Zuid in municipality Amsterdam.
\end{Verbatim}
\end{small}

\subsection{Book of life with information about household members}

Here is a book of life of a focal individual that includes information about their birth (from \textit{Persoontab}), their household (from \textit{Huishoudensbus}), residential location (from \textit{Objectbus}), and employment (from \textit{Spolisbus}). In this book, information is organized by domain and then chronologically within domain. The book also includes some information about people living in the same household as the focal individual. This example is taken from~\citet{verhagen_book_2025} (Figure 4).

\begin{small}
\begin{Verbatim}[breaklines=true]
This is the book of life of {{idnum-1}}.

Sex at birth: Female. Date of birth: Aug 1990.

From Aug 20 1990 until Sep 1 2012 {{idnum-1}} lived in a household of type couple with children as a child.
Other people in the household: [{{idnum-2}}, {{idnum-3}}].

This is the book of life of {{idnum-2}}.
Sex at birth: Female. Date of birth: Sep 1958.
This is the book of life of {{idnum-3}}.
Sex at birth: Male. Date of birth: Aug 1962.

From Sep 1 2012 until Jun 2 2020 {{idnum-1}} lived in a household of type student household as a household member.
Other people in the household: [{{idnum-4}}, {{idnum-5}}, {{idnum-6}}].

This is the book of life of {{idnum-4}}.
Sex at birth: Female. Date of birth: Jan 1992.
This is the book of life of {{idnum-5}}.
Sex at birth: Female. Date of birth: Mar 1989.
This is the book of life of {{idnum-6}}.
Sex at birth: Male. Date of birth: Apr 1995.

From Jun 3 2020 until Dec 21 2020 {{idnum-1}} lived in a household of type single person household as a single person.
Other people in the household: None.

From Dec 22 2020 until ongoing {{idnum-1}} lived in a household of type married couple without children as a household member.
Other people in the household: [{{idnum-7}}].

This is the book of life of {{idnum-7}}.
Sex at birth: Male. Date of birth: Nov 1992.

From Aug 20 1990 until Sep 12 2012 {{idnum-1}} lived in a residential house in neighborhood Plantagebuurt in municipality Amsterdam.

From Sep 12 2012 until ongoing {{idnum-1}} lived in an apartment in neighborhood Grachtengordel Zuid in municipality Amsterdam.

From Jan 1 2019 {{idnum-1}} worked for employer {{employer-idnum-1}} earning 2000 EUR per month working full-time.

This is the end of the book of life of {{idnum-1}}.
\end{Verbatim}    
\end{small}

\section*{Declarations}

\bmhead{Availability of data and materials}
The Dutch Population Registry data analyzed during the current study are not publicly available due to Dutch privacy law. De-identified data are available to qualified researchers via Statistics Netherlands (CBS) under a carefully governed access process~\citep{bakker_2014}. Replication code and aggregated results: \url{https://github.com/msalganik/satish-language-2026-replication}.

\bmhead{Competing interests}
The authors declare that they have no competing interests.

\bmhead{Funding}
This research was conducted in whole or in part using ODISSEI, the Open Data Infrastructure for Social Science and Economic Innovations (\url{https://ror.org/03m8v6t10}). Supported by grants from Princeton Precision Health, the Princeton AI Lab, and the Princeton Catalysis Initiative.

\bmhead{Authors' contributions}
All authors participated in the conceptualization.
VS, FH, ML, MV, and MJS conducted the analysis.
VS and MJS drafted the original manuscript.
All authors contributed to improving the manuscript.
All authors read and approved the final manuscript.

\bmhead{Acknowledgements}
We thank Abdullah Almaatouq, Gareth Cook, Tom Emery, Nanum Jeon, Shamus Khan, Anders Weile Larsen, Alessandra Rister Portinari Maranca, Arvind Narayanan, Mattie Niznik, Sarah Pedersen, Stephan Rabanser, Elizaveta Sivak, Gert Stulp, the Troyanskaya Lab, Veniamin Veselovsky, and Ohad Zeltzer-Zubida for helpful conversations. We especially thank Emily Cantrell and Hanzhang Ren, who were part of our larger ``megateam'' during PreFer.

\begingroup
\singlespacing
\setlength{\bibsep}{4pt}
\renewcommand\bibfont{\fontsize{10}{12}\selectfont}
\bibliography{references}

\begin{thebibliography}{76}
\providecommand{\natexlab}[1]{#1}
\providecommand{\url}[1]{{#1}}
\providecommand{\urlprefix}{URL }
\providecommand{\doi}[1]{\url{https://doi.org/#1}}
\providecommand{\eprint}[2][]{\url{#2}}
 \bibcommenthead

\bibitem[{Abbott(1988)}]{abbott_1988}
Abbott A (1988) Transcending general linear reality. Sociological Theory
  6(2):169. \doi{10.2307/202114}

\bibitem[{Abbott(1995)}]{abbott_sequence_1995}
Abbott A (1995) Sequence analysis: new methods for old ideas. Annual Review of
  Sociology 21(1):93--113. \doi{10.1146/annurev.so.21.080195.000521}

\bibitem[{Andrews et~al.(2024)Andrews, Kitagawa, and
  McCloskey}]{andrews_inference_2024}
Andrews I, Kitagawa T, McCloskey A (2024) Inference on winners. The Quarterly
  Journal of Economics 139(1):305--358. \doi{10.1093/qje/qjad043}

\bibitem[{Anthis et~al.(2025)Anthis, Liu, Richardson, Kozlowski, Koch,
  Brynjolfsson, Evans, and Bernstein}]{anthis_at_al_2025}
Anthis JR, Liu R, Richardson SM, et~al (2025) Position: {LLM} social
  simulations are a promising research method. In: Proceedings of the 42nd
  International Conference on Machine Learning, pp 81005--81034,
  \urlprefix\url{https://proceedings.mlr.press/v267/anthis25a.html}

\bibitem[{Arai et~al.(2025)Arai, Ishigaki, Kawarada, Miyao, Takamura, and
  Kobayashi}]{arai_evaluating_2025}
Arai M, Ishigaki T, Kawarada M, et~al (2025) Evaluating {LLM}s' ability to
  understand numerical time series for text generation. In: Proceedings of the
  18th International Natural Language Generation Conference, pp 232--248,
  \urlprefix\url{https://aclanthology.org/2025.inlg-main.16/}

\bibitem[{Argyle et~al.(2023)Argyle, Busby, Fulda, Gubler, Rytting, and
  Wingate}]{argyle_out_2023}
Argyle LP, Busby EC, Fulda N, et~al (2023) Out of one, many: using language
  models to simulate human samples. Political Analysis 31(3):337--351.
  \doi{10.1017/pan.2023.2}

\bibitem[{Athey et~al.(2025)Athey, Brunborg, Du, Kanodia, and Vafa}]{vafa_2025}
Athey S, Brunborg H, Du T, et~al (2025) {LABOR}-{LLM}: language-based
  occupational representations with large language models.
  {\href{https://arxiv.org/abs/2406.17972}{{arXiv:2406.17972}}}

\bibitem[{Bai et~al.(2025)Bai, Wang, Sucholutsky, and
  Griffiths}]{bai_explicitly_2025}
Bai X, Wang A, Sucholutsky I, et~al (2025) Explicitly unbiased large language
  models still form biased associations. Proceedings of the National Academy of
  Sciences 122(8):e2416228122. \doi{10.1073/pnas.2416228122}

\bibitem[{Bail(2024)}]{bail_2024}
Bail CA (2024) Can generative {AI} improve social science? Proceedings of the
  National Academy of Sciences 121(21):e2314021121.
  \doi{10.1073/pnas.2314021121}

\bibitem[{Bakker et~al.(2014)Bakker, Van~Rooijen, and Van~Toor}]{bakker_2014}
Bakker BF, Van~Rooijen J, Van~Toor L (2014) The system of social statistical
  datasets of {Statistics} {Netherlands}: an integral approach to the
  production of register-based social statistics. Statistical Journal of the
  IAOS 30(4):411--424. \doi{10.3233/sji-140803}

\bibitem[{Balan et~al.(1969)Balan, Browning, Jelin, and
  Litzler}]{balan_computerized_1969}
Balan J, Browning HL, Jelin E, et~al (1969) A computerized approach to the
  processing and analysis of life histories obtained in sample surveys.
  Behavioral Science 14(2):105--120. \doi{10.1002/bs.3830140204}

\bibitem[{Bauer et~al.(2015)Bauer, Thorpe, and Brunet}]{bauer_quiet_2015}
Bauer P, Thorpe A, Brunet G (2015) The quiet revolution of numerical weather
  prediction. Nature 525(7567):47--55. \doi{10.1038/nature14956}

\bibitem[{Beck et~al.(2026)Beck, Hellstrand, and Myrskyl{\"a}}]{beck_more_2026}
Beck KC, Hellstrand J, Myrskyl{\"a} M (2026) More education and fewer children?
  {The} contribution of educational enrollment and attainment to the fertility
  decline in {Norway}. Demography 63(1):323--349.
  \doi{10.1215/00703370-12475875}

\bibitem[{Bhrolch{\'a}in and Timaeus(1985)}]{bhrolchain_general_1985}
Bhrolch{\'a}in MN, Timaeus IM (1985) A general approach to the machine handling
  of event history data. Social Science Information 24(1):161--188.
  \doi{10.1177/053901885024001008}

\bibitem[{Bisbee et~al.(2024)Bisbee, Clinton, Dorff, Kenkel, and
  Larson}]{bisbee_synthetic_2024}
Bisbee J, Clinton JD, Dorff C, et~al (2024) Synthetic replacements for human
  survey data? {The} perils of large language models. Political Analysis
  32(4):401--416. \doi{10.1017/pan.2024.5}

\bibitem[{Bodnar et~al.(2025)Bodnar, Bruinsma, Lucic, Stanley, Allen,
  Brandstetter, Garvan, Riechert, Weyn, Dong et~al.}]{bodnar_foundation_2025}
Bodnar C, Bruinsma WP, Lucic A, et~al (2025) A foundation model for the {Earth}
  system. Nature 641(8065):1180--1187. \doi{10.1038/s41586-025-09005-y}

\bibitem[{Bommasani et~al.(2022)Bommasani, Hudson, Adeli, Altman, Arora, von
  Arx, Bernstein, Bohg, Bosselut, Brunskill, Brynjolfsson, Buch, Card,
  Castellon, Chatterji, Chen, Creel, Davis, Demszky, Donahue, Doumbouya,
  Durmus, Ermon, Etchemendy, Ethayarajh, Fei-Fei, Finn, Gale, Gillespie, Goel,
  Goodman, Grossman, Guha, Hashimoto, Henderson, Hewitt, Ho, Hong, Hsu, Huang,
  Icard, Jain, Jurafsky, Kalluri, Karamcheti, Keeling, Khani, Khattab, Koh,
  Krass, Krishna, Kuditipudi, Kumar, Ladhak, Lee, Lee, Leskovec, Levent, Li,
  Li, Ma, Malik, Manning, Mirchandani, Mitchell, Munyikwa, Nair, Narayan,
  Narayanan, Newman, Nie, Niebles, Nilforoshan, Nyarko, Ogut, Orr,
  Papadimitriou, Park, Piech, Portelance, Potts, Raghunathan, Reich, Ren, Rong,
  Roohani, Ruiz, Ryan, Ré, Sadigh, Sagawa, Santhanam, Shih, Srinivasan,
  Tamkin, Taori, Thomas, Tramèr, Wang, Wang, Wu, Wu, Wu, Xie, Yasunaga, You,
  Zaharia, Zhang, Zhang, Zhang, Zhang, Zheng, Zhou, and Liang}]{bommasani_2022}
Bommasani R, Hudson DA, Adeli E, et~al (2022) On the opportunities and risks of
  foundation models.
  {\href{https://arxiv.org/abs/2108.07258}{{arXiv:2108.07258}}}

\bibitem[{Broska et~al.(2025)Broska, Howes, and Van~Loon}]{broska_2025}
Broska D, Howes M, Van~Loon A (2025) The mixed subjects design: treating large
  language models as potentially informative observations. Sociological Methods
  \& Research 54(3):1074--1109. \doi{10.1177/00491241251326865}

\bibitem[{Cawley and Talbot(2010)}]{cawley_over_2010}
Cawley GC, Talbot NL (2010) On over-fitting in model selection and subsequent
  selection bias in performance evaluation. Journal of Machine Learning
  Research 11(70):2079--2107.
  \urlprefix\url{https://jmlr.org/papers/v11/cawley10a.html}

\bibitem[{Chae and Davidson(2026)}]{chae_large_2026}
Chae Y, Davidson T (2026) Large language models for text classification: from
  zero-shot learning to instruction-tuning. Sociological Methods \& Research
  55(2):501--567. \doi{10.1177/00491241251325243}

\bibitem[{Christen et~al.(2023)Christen, Hand, and
  Kirielle}]{christen_review_2023}
Christen P, Hand DJ, Kirielle N (2023) A review of the {F}-measure: its
  history, properties, criticism, and alternatives. ACM Computing Surveys
  56(3):1--24. \doi{10.1145/3606367}

\bibitem[{Cornwell(2015)}]{cornwell_2015}
Cornwell B (2015) Social Sequence Analysis: Methods and Applications.
  Structural analysis in the social sciences, Cambridge University Press, New
  York, \doi{10.1017/cbo9781316212530}

\bibitem[{Cruz et~al.(2024)Cruz, Hardt, and
  Mendler-D\"{u}nner}]{cruz_evaluating_2024}
Cruz AF, Hardt M, Mendler-D\"{u}nner C (2024) Evaluating language models as
  risk scores. In: Advances in Neural Information Processing Systems, pp
  97378--97407, \doi{10.52202/079017-3089}

\bibitem[{Cui et~al.(2024)Cui, Wang, Maan, Pang, Luo, Duan, and
  Wang}]{cui_scgpt_2024}
Cui H, Wang C, Maan H, et~al (2024) {scGPT}: toward building a foundation model
  for single-cell multi-omics using generative {AI}. Nature Methods
  21(8):1470--1480. \doi{10.1038/s41592-024-02201-0}

\bibitem[{Dettmers et~al.(2023)Dettmers, Pagnoni, Holtzman, and
  Zettlemoyer}]{dettmers_qlora_2023}
Dettmers T, Pagnoni A, Holtzman A, et~al (2023) {QLoRA}: efficient finetuning
  of quantized {LLMs}. In: Advances in Neural Information Processing Systems,
  pp 10088--10115, \doi{10.52202/075280-0441}

\bibitem[{Dinh et~al.(2022)Dinh, Zeng, Zhang, Lin, Gira, Rajput, Sohn,
  Papailiopoulos, and Lee}]{dinh_lift_2022}
Dinh T, Zeng Y, Zhang R, et~al (2022) {LIFT}: language-interfaced fine-tuning
  for non-language machine learning tasks. In: Advances in Neural Information
  Processing Systems, pp 11763--11784, \doi{10.52202/068431-0855}

\bibitem[{Dubey et~al.(2024)Dubey, Jauhri, Pandey, Kadian, Al-Dahle, Letman,
  Mathur, Schelten, Yang, Fan, Goyal, Hartshorn, Yang, Mitra, Sravankumar,
  Korenev, Hinsvark, Rao, Zhang, Rodriguez, Gregerson, Spataru, Roziere, Biron,
  Tang, Chern, Caucheteux, Nayak, Bi, Marra, McConnell, Keller, Touret, Wu,
  Wong, Ferrer, Nikolaidis, Allonsius, Song, Pintz, Livshits, Esiobu,
  Choudhary, Mahajan, Garcia-Olano, Perino, Hupkes, Lakomkin, AlBadawy,
  Lobanova, Dinan, Smith, Radenovic, Zhang, Synnaeve, Lee, Anderson, Nail,
  Mialon, Pang, Cucurell, Nguyen, Korevaar, Xu, Touvron, Zarov, Ibarra,
  Kloumann, Misra, Evtimov, Copet, Lee, Geffert, Vranes, Park, Mahadeokar,
  Shah, van~der Linde, Billock, Hong, Lee, Fu, Chi, Huang, Liu, Wang, Yu,
  Bitton, Spisak, Park, Rocca, Johnstun, Saxe, Jia, Alwala, Upasani, Plawiak,
  Li, Heafield, Stone, El-Arini, Iyer, Malik, Chiu, Bhalla, Rantala-Yeary,
  van~der Maaten, Chen, Tan, Jenkins, Martin, Madaan, Malo, Blecher, Landzaat,
  de~Oliveira, Muzzi, Pasupuleti, Singh, Paluri, Kardas, Oldham, Rita, Pavlova,
  Kambadur, Lewis, Si, Singh, Hassan, Goyal, Torabi, Bashlykov, Bogoychev,
  Chatterji, Duchenne, Çelebi, Alrassy, Zhang, Li, Vasic, Weng, Bhargava,
  Dubal, Krishnan, Koura, Xu, He, Dong, Srinivasan, Ganapathy, Calderer,
  Cabral, Stojnic, Raileanu, Girdhar, Patel, Sauvestre, Polidoro, Sumbaly,
  Taylor, Silva, Hou, Wang, Hosseini, Chennabasappa, Singh, Bell, Kim, Edunov,
  Nie, Narang, Raparthy, Shen, Wan, Bhosale, Zhang, Vandenhende, Batra,
  Whitman, Sootla, Collot, Gururangan, Borodinsky, Herman, Fowler, Sheasha,
  Georgiou, Scialom, Speckbacher, Mihaylov, Xiao, Karn, Goswami, Gupta,
  Ramanathan, Kerkez, Gonguet, Do, Vogeti, Petrovic, Chu, Xiong, Fu, Meers,
  Martinet, Wang, Tan, Xie, Jia, Wang, Goldschlag, Gaur, Babaei, Wen, Song,
  Zhang, Li, Mao, Coudert, Yan, Chen, Papakipos, Singh, Grattafiori, Jain,
  Kelsey, Shajnfeld, Gangidi, Victoria, Goldstand, Menon, Sharma, Boesenberg,
  Vaughan, Baevski, Feinstein, Kallet, Sangani, Yunus, Lupu, Alvarado, Caples,
  Gu, Ho, Poulton, Ryan, Ramchandani, Franco, Saraf, Chowdhury, Gabriel,
  Bharambe, Eisenman, Yazdan, James, Maurer, Leonhardi, Huang, Loyd, De~Paola,
  Paranjape, Liu, Wu, Ni, Hancock, Wasti, Spence, Stojkovic, Gamido, Montalvo,
  Parker, Burton, Mejia, Wang, Kim, Zhou, Hu, Chu, Cai, Tindal, Feichtenhofer,
  Civin, Beaty, Kreymer, Li, Wyatt, Adkins, Xu, Testuggine, David, Parikh,
  Liskovich, Foss, Wang, Le, Holland, Dowling, Jamil, Montgomery, Presani,
  Hahn, Wood, Brinkman, Arcaute, Dunbar, Smothers, Sun, Kreuk, Tian, Ozgenel,
  Caggioni, Guzmán, Kanayet, Seide, Florez, Schwarz, Badeer, Swee, Halpern,
  Thattai, Herman, Sizov, Zhang, Lakshminarayanan, Shojanazeri, Zou, Wang, Zha,
  Habeeb, Rudolph, Suk, Aspegren, Goldman, Damlaj, Molybog, Tufanov, Veliche,
  Gat, Weissman, Geboski, Kohli, Asher, Gaya, Marcus, Tang, Chan, Zhen,
  Reizenstein, Teboul, Zhong, Jin, Yang, Cummings, Carvill, Shepard, McPhie,
  Torres, Ginsburg, Wang, Wu, U, Saxena, Prasad, Khandelwal, Zand, Matosich,
  Veeraraghavan, Michelena, Li, Huang, Chawla, Lakhotia, Huang, Chen, Garg, A,
  Silva, Bell, Zhang, Guo, Yu, Moshkovich, Wehrstedt, Khabsa, Avalani, Bhatt,
  Tsimpoukelli, Mankus, Hasson, Lennie, Reso, Groshev, Naumov, Lathi, Keneally,
  Seltzer, Valko, Restrepo, Patel, Vyatskov, Samvelyan, Clark, Macey, Wang,
  Hermoso, Metanat, Rastegari, Bansal, Santhanam, Parks, White, Bawa, Singhal,
  Egebo, Usunier, Laptev, Dong, Zhang, Cheng, Chernoguz, Hart, Salpekar,
  Kalinli, Kent, Parekh, Saab, Balaji, Rittner, Bontrager, Roux, Dollar,
  Zvyagina, Ratanchandani, Yuvraj, Liang, Alao, Rodriguez, Ayub, Murthy,
  Nayani, Mitra, Li, Hogan, Battey, Wang, Maheswari, Howes, Rinott, Bondu,
  Datta, Chugh, Hunt, Dhillon, Sidorov, Pan, Verma, Yamamoto, Ramaswamy,
  Lindsay, Feng, Lin, Zha, Shankar, Zhang, Wang, Agarwal, Sajuyigbe, Chintala,
  Max, Chen, Kehoe, Satterfield, Govindaprasad, Gupta, Cho, Virk, Subramanian,
  Choudhury, Goldman, Remez, Glaser, Best, Kohler, Robinson, Li, Zhang,
  Matthews, Chou, Shaked, Vontimitta, Ajayi, Montanez, Mohan, Kumar, Mangla,
  Albiero, Ionescu, Poenaru, Mihailescu, Ivanov, Li, Wang, Jiang, Bouaziz,
  Constable, Tang, Wang, Wu, Wang, Xia, Wu, Gao, Chen, Hu, Jia, Qi, Li, Zhang,
  Zhang, Adi, Nam, Wang, Hao, Qian, He, Rait, DeVito, Rosnbrick, Wen, Yang, and
  Zhao}]{llama3_2024}
Dubey A, Jauhri A, Pandey A, et~al (2024) The {Llama} 3 herd of models.
  {\href{https://arxiv.org/abs/2407.21783}{{arXiv:2407.21783}}}

\bibitem[{Dunn(1946)}]{dunn_record_1946}
Dunn HL (1946) Record linkage. American Journal of Public Health
  36(12):1412--1416. \doi{10.2105/ajph.36.12.1412}

\bibitem[{Egami et~al.(2024)Egami, Hinck, Stewart, and Wei}]{egami_using_2024}
Egami N, Hinck M, Stewart BM, et~al (2024) Using large language model
  annotations for the social sciences: a general framework of using predicted
  variables in downstream analyses. Working paper,
  \urlprefix\url{https://naokiegami.com/paper/dsl_ss.pdf}

\bibitem[{Elder~Jr(1994)}]{elder_time_1994}
Elder~Jr GH (1994) Time, human agency, and social change: perspectives on the
  life course. Social Psychology Quarterly 57(1):4--15. \doi{10.2307/2786971}

\bibitem[{Gallegos et~al.(2024)Gallegos, Rossi, Barrow, Tanjim, Kim,
  Dernoncourt, Yu, Zhang, and Ahmed}]{gallegos_bias_2024}
Gallegos IO, Rossi RA, Barrow J, et~al (2024) Bias and fairness in large
  language models: a survey. Computational Linguistics 50(3):1097--1179.
  \doi{10.1162/coli_a_00524}

\bibitem[{Garcia-Bernardo et~al.(2025)Garcia-Bernardo, Jaspers, Machado, Plach,
  and van Leeuwen}]{garcia-bernardo_prediction_2025}
Garcia-Bernardo J, Jaspers E, Machado W, et~al (2025) Prediction gaps as
  pathways to explanation: rethinking educational outcomes through differences
  in model performance.
  {\href{https://arxiv.org/abs/2506.22993}{{arXiv:2506.22993}}}

\bibitem[{Gardner et~al.(2024)Gardner, Perdomo, and Schmidt}]{gardner_2024}
Gardner J, Perdomo JC, Schmidt L (2024) Large scale transfer learning for
  tabular data via language modeling. In: Advances in Neural Information
  Processing Systems, pp 45155--45205, \doi{10.52202/079017-1435}

\bibitem[{Gentzkow et~al.(2019)Gentzkow, Kelly, and Taddy}]{gentzkow_text_2019}
Gentzkow M, Kelly B, Taddy M (2019) Text as data. Journal of Economic
  Literature 57(3):535--574. \doi{10.1257/jel.20181020}

\bibitem[{Grimmer et~al.(2022)Grimmer, Roberts, and
  Stewart}]{grimmer_text_2022}
Grimmer J, Roberts ME, Stewart BM (2022) Text as Data: A New Framework for
  Machine Learning and the Social Sciences. Princeton University Press,
  Princeton, NJ

\bibitem[{Hegselmann et~al.(2023)Hegselmann, Buendia, Lang, Agrawal, Jiang, and
  Sontag}]{hegselmann_tabllm_2023}
Hegselmann S, Buendia A, Lang H, et~al (2023) {TabLLM}: few-shot classification
  of tabular data with large language models. In: Proceedings of the 26th
  International Conference on Artificial Intelligence and Statistics, pp
  5549--5581,
  \urlprefix\url{https://proceedings.mlr.press/v206/hegselmann23a.html}

\bibitem[{Hofman et~al.(2017)Hofman, Sharma, and
  Watts}]{hofman_prediction_2017}
Hofman JM, Sharma A, Watts DJ (2017) Prediction and explanation in social
  systems. Science 355(6324):486--488. \doi{10.1126/science.aal3856}

\bibitem[{Hu et~al.(2022)Hu, Shen, Wallis, Allen-Zhu, Li, Wang, Wang, and
  Chen}]{hu_lora_2022}
Hu EJ, Shen Y, Wallis P, et~al (2022) {LoRA}: low-rank adaptation of large
  language models. In: The Tenth International Conference on Learning
  Representations, \urlprefix\url{https://openreview.net/forum?id=nZeVKeeFYf9}

\bibitem[{Hullman et~al.(2026)Hullman, Broska, Sun, and
  Shaw}]{hullman_this_2026}
Hullman J, Broska D, Sun H, et~al (2026) This human study did not involve human
  subjects: validating {LLM} simulations as behavioral evidence.
  {\href{https://arxiv.org/abs/2602.15785}{{arXiv:2602.15785}}}

\bibitem[{Jean et~al.(2016)Jean, Burke, Xie, Alampay~Davis, Lobell, and
  Ermon}]{jean_combining_2016}
Jean N, Burke M, Xie M, et~al (2016) Combining satellite imagery and machine
  learning to predict poverty. Science 353(6301):790--794.
  \doi{10.1126/science.aaf7894}

\bibitem[{Ji et~al.(2026)Ji, Yuan, Getzen, Cho, Jordan, Mei, Weston, Su, Xu,
  and Zhang}]{ji_overvew_2026}
Ji W, Yuan W, Getzen E, et~al (2026) An overview of large language models for
  statisticians. The American Statistician pp 1--49.
  \doi{10.1080/00031305.2026.2657480}

\bibitem[{Karweit(1973)}]{karweit_storage_1973}
Karweit N (1973) Storage and retrieval of life history data. Social Science
  Research 2(1):41--50. \doi{10.1016/0049-089x(73)90021-5}

\bibitem[{Karweit and Kertzer(1998)}]{karweit_data_1998}
Karweit N, Kertzer D (1998) Data organization and conceptualization. In: Giele
  JZ, Elder GH (eds) Methods of {Life} {Course} {Research}: {Qualitative} and
  {Quantitative} {Approaches}. SAGE Publications, Inc., p 81--97,
  \doi{10.4135/9781483348919.n4}

\bibitem[{Kim and Lee(2026)}]{kim_ai-augmented_2026}
Kim J, Lee B (2026) {AI}-augmented surveys: leveraging large language models
  and surveys for opinion prediction. Sociological Methodology
  \doi{10.1177/00811750261506352}

\bibitem[{Kindel et~al.(2019)Kindel, Bansal, Catena, Hartshorne, Jaeger,
  Koffman, McLanahan, Phillips, Rouhani, Vinh, and
  Salganik}]{kindel_improving_2019}
Kindel AT, Bansal V, Catena KD, et~al (2019) Improving metadata infrastructure
  for complex surveys: insights from the {Fragile} {Families} {Challenge}.
  Socius 5:2378023118817378. \doi{10.1177/2378023118817378}

\bibitem[{Kozlowski and Evans(2025)}]{kozlowski_evans_2025}
Kozlowski AC, Evans J (2025) Simulating subjects: the promise and peril of
  artificial intelligence stand-ins for social agents and interactions.
  Sociological Methods \& Research 54(3):1017--1073.
  \doi{10.1177/00491241251337316}

\bibitem[{Leung and Bovy(2023)}]{leung_et_al_2023}
Leung HW, Bovy J (2023) Towards an astronomical foundation model for stars with
  a transformer-based model. Monthly Notices of the Royal Astronomical Society
  527(1):1494--1520. \doi{10.1093/mnras/stad3015}

\bibitem[{Liao et~al.(2022)Liao, Bolano, Brzinsky-Fay, Cornwell, Fasang,
  Helske, Piccarreta, Raab, Ritschard, Struffolino, and
  Studer}]{liao_sequence_2022}
Liao TF, Bolano D, Brzinsky-Fay C, et~al (2022) Sequence analysis: its past,
  present, and future. Social Science Research 107:102772.
  \doi{10.1016/j.ssresearch.2022.102772}

\bibitem[{Liu et~al.(2026)Liu, Xi, Yeoh, and Jackson}]{liu_lifesentence_2026}
Liu S, Xi M, Yeoh W, et~al (2026) {LifeSentence}: language models can encode
  human life course trajectories from longitudinal panel data.
  {\href{https://arxiv.org/abs/2606.11220}{{arXiv:2606.11220}}}

\bibitem[{Mania et~al.(2019)Mania, Miller, Schmidt, Hardt, and
  Recht}]{mania_model_2019}
Mania H, Miller J, Schmidt L, et~al (2019) Model similarity mitigates test set
  overuse. In: Advances in Neural Information Processing Systems, pp
  9993--10002,
  \urlprefix\url{https://proceedings.neurips.cc/paper_files/paper/2019/hash/48237d9f2dea8c74c2a72126cf63d933-Abstract.html}

\bibitem[{Mayer(2009)}]{mayer_new_2009}
Mayer KU (2009) New directions in life course research. Annual Review of
  Sociology 35(1):413--433. \doi{10.1146/annurev.soc.34.040507.134619}

\bibitem[{Pan and Yang(2010)}]{pan_survey_2010}
Pan SJ, Yang Q (2010) A survey on transfer learning. IEEE Transactions on
  Knowledge and Data Engineering 22(10):1345--1359. \doi{10.1109/tkde.2009.191}

\bibitem[{Park et~al.(2026)Park, Zou, Kamphorst, Egan, Shaw, Hill, Cai, Morris,
  Liang, Willer et~al.}]{park_llm_2026}
Park JS, Zou CQ, Kamphorst J, et~al (2026) {LLM} agents grounded in
  self-reports enable general-purpose simulation of individuals.
  {\href{https://arxiv.org/abs/2411.10109}{{arXiv:2411.10109}}}

\bibitem[{Peng et~al.(2026)Peng, Brucks, Gui, Merlau, Fan, Sliman, Johnson,
  Althenayyan, Bellezza, Donati et~al.}]{peng_digital_2026}
Peng T, Brucks M, Gui G, et~al (2026) Digital twins are funhouse mirrors: five
  systematic distortions. Science Advances 12(36):eaeh8260.
  \doi{10.1126/sciadv.aeh8260}

\bibitem[{Raffel et~al.(2020)Raffel, Shazeer, Roberts, Lee, Narang, Matena,
  Zhou, Li, and Liu}]{raffel_exploring_2020}
Raffel C, Shazeer N, Roberts A, et~al (2020) Exploring the limits of transfer
  learning with a unified text-to-text transformer. Journal of Machine Learning
  Research 21(140):1--67.
  \urlprefix\url{https://jmlr.org/papers/v21/20-074.html}

\bibitem[{Rothschild et~al.(2026)Rothschild, Marlar, Amaya, Barari, Buskirk,
  Cobb, Gennai, Hillygus, Korlakai~Vinayak, Krupenkin, Lee, Steiger, and
  Webb}]{rothschild_responsible_2026}
Rothschild D, Marlar J, Amaya A, et~al (2026) Responsible {AI} integration in
  survey research. Tech. rep., American Association for Public Opinion
  Research,
  \urlprefix\url{https://aapor.org/wp-content/uploads/2026/05/Responsible-AI-Integration-In-Survey-Research.pdf}

\bibitem[{Salganik(2018)}]{salganik_bit_2018}
Salganik MJ (2018) Bit by Bit: Social Research in the Digital Age. Princeton
  University Press, Princeton, NJ

\bibitem[{Salganik et~al.(2020)Salganik, Lundberg, Kindel, Ahearn, Al-Ghoneim,
  Almaatouq, Altschul, Brand, Carnegie, Compton, Datta, Davidson, Filippova,
  Gilroy, Goode, Jahani, Kashyap, Kirchner, McKay, Morgan, Pentland, Polimis,
  Raes, Rigobon, Roberts, Stanescu, Suhara, Usmani, Wang, Adem, Alhajri,
  AlShebli, Amin, Amos, Argyle, Baer-Bositis, Freese, Gadgil, Gagne, Gao,
  Halpern-Manners, Hashim, Hausen, He, Higuera, Hogan, Horwitz, Hummel, Jain,
  Jin, Jurgens, Kaminski, Karapetyan, Kim, Leizman, Liu, Mercado-Garcia, Mocz,
  Mueller-Gastell, Musse, Niu, Nowak, Omidvar, Or, Ouyang, Pinto, Porter,
  Porter, Qian, Rauf, Sargsyan, Schaffner, Schnabel, Schonfeld, Sender, Tang,
  Tsurkov, van Loon, Varol, Wang, Wang, Wang, Wang, Weissman, Whitaker,
  Wolters, Woon, Wu, Wu, Yang, Yin, Zhao, Zhu, Brooks-Gunn, Engelhardt, Hardt,
  Knox, Levy, Narayanan, Stewart, Watts, and McLanahan}]{salganik_et_al_2020}
Salganik MJ, Lundberg I, Kindel AT, et~al (2020) Measuring the predictability
  of life outcomes with a scientific mass collaboration. Proceedings of the
  National Academy of Sciences 117(15):8398--8403.
  \doi{10.1073/pnas.1915006117}

\bibitem[{Savcisens et~al.(2023)Savcisens, Eliassi-Rad, Hansen, Mortensen,
  Lilleholt, Rogers, Zettler, and Lehmann}]{savcisens_2023}
Savcisens G, Eliassi-Rad T, Hansen LK, et~al (2023) Using sequences of
  life-events to predict human lives. Nature Computational Science 4(1):43--56.
  \doi{10.1038/s43588-023-00573-5}

\bibitem[{Scheerman et~al.(2021)Scheerman, Zarrabi, Kruiten, Mogé, Voort,
  Langedijk, Schoonhoven, and Emery}]{scheerman_secure_2021}
Scheerman M, Zarrabi N, Kruiten M, et~al (2021) Secure platform for processing
  sensitive data on shared {HPC} systems.
  {\href{https://arxiv.org/abs/2103.14679}{{arXiv:2103.14679}}}

\bibitem[{Shmatko et~al.(2025)Shmatko, Jung, Gaurav, Brunak, Mortensen, Birney,
  Fitzgerald, and Gerstung}]{shmatko_2025}
Shmatko A, Jung AW, Gaurav K, et~al (2025) Learning the natural history of
  human disease with generative transformers. Nature 647:248--256.
  \doi{10.1038/s41586-025-09529-3}

\bibitem[{Sivak et~al.(2024)Sivak, Pankowska, Mendrik, Emery, Garcia-Bernardo,
  Höcük, Karpinska, Maineri, Mulder, Nissim, and Stulp}]{sivak_2024}
Sivak E, Pankowska P, Mendrik A, et~al (2024) Combining the strengths of
  {Dutch} survey and register data in a data challenge to predict fertility
  ({PreFer}). Journal of Computational Social Science 7(2):1403--1431.
  \doi{10.1007/s42001-024-00275-6}

\bibitem[{Solaiman(2023)}]{solaiman_gradient_2023}
Solaiman I (2023) The gradient of generative {AI} release: methods and
  considerations. In: Proceedings of the 2023 {ACM} Conference on Fairness,
  Accountability, and Transparency, pp 111--122, \doi{10.1145/3593013.3593981}

\bibitem[{Stark et~al.(2026)Stark, Sopasakis, Hall, and
  Grillitsch}]{stark_using_2026}
Stark P, Sopasakis A, Hall O, et~al (2026) Using text-based life trajectories
  from {Swedish} register data to predict residential mobility with pretrained
  transformers. In: {Pacific-Asia} Conference on Knowledge Discovery and Data
  Mining, pp 487--498, \doi{10.1007/978-981-92-1468-6_34}

\bibitem[{Suh et~al.(2025)Suh, Jahanparast, Moon, Kang, and
  Chang}]{suh_language_2025}
Suh J, Jahanparast E, Moon S, et~al (2025) Language model fine-tuning on scaled
  survey data for predicting distributions of public opinions. In: Proceedings
  of the 63rd Annual Meeting of the {Association} for {Computational}
  {Linguistics} (Volume 1: Long Papers), pp 21147--21170,
  \doi{10.18653/v1/2025.acl-long.1028}

\bibitem[{Than et~al.(2025)Than, Fan, Law, Nelson, and McCall}]{than_2025}
Than N, Fan L, Law T, et~al (2025) Updating “{The} future of coding”:
  qualitative coding with generative large language models. Sociological
  Methods \& Research 54(3):849--888. \doi{10.1177/00491241251339188}

\bibitem[{Thomas and Znaniecki(1918)}]{thomas_polish_1918}
Thomas WI, Znaniecki F (1918) The {Polish} Peasant in {Europe} and {America},
  vol~1. Gorham Press

\bibitem[{Vafa et~al.(2024)Vafa, Palikot, Du, Kanodia, Athey, and
  Blei}]{vafa_2024_career}
Vafa K, Palikot E, Du T, et~al (2024) {CAREER}: a foundation model for labor
  sequence data. Transactions on Machine Learning Research
  \urlprefix\url{https://openreview.net/forum?id=4i1MXH8Sle}

\bibitem[{Vecgaile et~al.(2025)Vecgaile, Spata, Vecchietti, and
  Zagheni}]{vecgaile_et_al_2025}
Vecgaile L, Spata A, Vecchietti LF, et~al (2025) Predicting individual life
  trajectories: addressing uncertainty in social employment transitions.
  \doi{10.31235/osf.io/7ut9m_v1}

\bibitem[{Verhagen et~al.(2025)Verhagen, Stroebl, Liu, Liu, and
  Salganik}]{verhagen_book_2025}
Verhagen MD, Stroebl B, Liu T, et~al (2025) The book of life approach: enabling
  richness and scale for life course research.
  {\href{https://arxiv.org/abs/2507.03027}{{arXiv:2507.03027}}}

\bibitem[{Viering and Loog(2023)}]{viering_shape_2023}
Viering T, Loog M (2023) The shape of learning curves: a review. IEEE
  Transactions on Pattern Analysis and Machine Intelligence 45(6):7799--7819.
  \doi{10.1109/tpami.2022.3220744}

\bibitem[{Walsh et~al.(2024)Walsh, Gass, Pollan, Wright, Galvez, Kasmanoff,
  Naradowsky, Spalding, Parr, and Baydin}]{walsh_et_al_2024}
Walsh J, Gass DG, Pollan RR, et~al (2024) A foundation model for the {Solar}
  {Dynamics} {Observatory}.
  {\href{https://arxiv.org/abs/2410.02530}{{arXiv:2410.02530}}}

\bibitem[{Wang et~al.(2025)Wang, Morgenstern, and Dickerson}]{wang_large_2025}
Wang A, Morgenstern J, Dickerson JP (2025) Large language models that replace
  human participants can harmfully misportray and flatten identity groups.
  Nature Machine Intelligence 7:400--411. \doi{10.1038/s42256-025-00986-z}

\bibitem[{Waxler et~al.(2025)Waxler, Blazek, White, Sneider, Chung,
  Nagarathnam, Williams, Voeller, Wong, Swanhorst, Zhang, Usuyama, Wong,
  Naumann, Poon, Loza, Meeker, Hain, and Shah}]{waxler_generative_2025}
Waxler S, Blazek P, White D, et~al (2025) Generative medical event models
  improve with scale.
  {\href{https://arxiv.org/abs/2508.12104}{{arXiv:2508.12104}}}

\bibitem[{Zhang et~al.(2024)Zhang, Liu, Cherry, and Firat}]{zhang_when_2024}
Zhang B, Liu Z, Cherry C, et~al (2024) When scaling meets {LLM} finetuning: the
  effect of data, model and finetuning method. In: The Twelfth International
  Conference on Learning Representations,
  \urlprefix\url{https://openreview.net/forum?id=5HCnKDeTws}

\bibitem[{Zhang et~al.(2026)Zhang, Dong, Li, Zhang, Sun, Wang, Li, Hu, Zhang,
  Wang et~al.}]{zhang_instruction_2026}
Zhang S, Dong L, Li X, et~al (2026) Instruction tuning for large language
  models: a survey. ACM Computing Surveys 58(7):1--36. \doi{10.1145/3777411}

\end{thebibliography}
\endgroup

\end{document}